\iftrue
\documentclass[aps,prl,twocolumn,
			   groupedaddress,superscriptaddress,
			   amsfonts,amssymb,amsmath,
			   citeautoscript,
			   a4paper]{revtex4-1}
\else
\documentclass[aps,pra,preprint,
			   groupedaddress,superscriptaddress,
			   amsfonts,amssymb,amsmath,
			   citeautoscript,
			   a4paper]{revtex4-1}
\fi

\usepackage{xcolor,soul}
\usepackage[pdftex]{hyperref}
\hypersetup{colorlinks,
			linkcolor={blue!75!black!80!yellow},
			citecolor={blue!75!black!80!yellow},
			urlcolor={blue!75!black!80!yellow},
			pdfstartview=FitH}
\usepackage{graphicx}
\usepackage{mathrsfs}
\usepackage{xspace}
\usepackage{braket}
\usepackage{xr}
\usepackage{gensymb} 
\usepackage{xcite}
\usepackage{stmaryrd} 
\usepackage[UKenglish]{babel}
\usepackage{placeins} 
\usepackage{bbm}
\usepackage{physics}
\usepackage{siunitx}
\usepackage{float}

\DeclareSIUnit[number-unit-product=]\percent{\char`\%} 

\usepackage{txfonts}  
\usepackage{txfontsb} 

\makeatletter
\newcommand*{\addFileDependency}[1]{
  \typeout{(#1)}
  \@addtofilelist{#1}
  \IfFileExists{#1}{}{\typeout{No file #1.}}
}
\makeatother

\makeatletter
\renewcommand\@make@capt@title[2]{%
	\@ifx@empty\float@link{\@firstofone}{\expandafter\href\expandafter{\float@link}}%
	\sffamily{\textbf{#1}}\@caption@fignum@sep#2
}%

\makeatother

\newcommand{\appropto}{\mathrel{\vcenter{
			\offinterlineskip\halign{\hfil$##$\cr
				\propto\cr\noalign{\kern2pt}\sim\cr\noalign{\kern-2pt}}}}}

\usepackage{textcomp} 
\usepackage{xifthen}
\usepackage{etoolbox}
\newboolean{togglecomments}
\newboolean{togglechanges}

\setboolean{togglecomments}{true}
\setboolean{togglechanges}{false}

\usepackage[nameinlink, capitalize]{cleveref}
\newcommand{\hnamecref}[1]{\hyperref[#1]{\namecref{#1}}} 
\crefname{figure}{Figure}{Figures}
\Crefname{figure}{Fig.}{Figs.}
\Crefname{section}{Sec.}{Secs.}
\crefname{equation}{Eq.}{Eqs.}

\newcommand{\comment}[2]{%
    \ifbool{togglecomments}%
    {\textcolor{blue!70!black}{\small\textsf{%
    \textsuperscript{\textsc{\textsf{\MakeLowercase{#1}}}}%
    [#2]}}} 
    {}}     
\newcommand{\swap}[2]{\ifbool{togglechanges}
    {#2}  
    {\textcolor{red!70!black}{[#1]}\textrightarrow{}\textcolor{green!50!black}{[#2]}}}
\newcommand{\remove}[1]{\ifbool{togglechanges}
    {}    
    {\textcolor{red!70!black}{#1}}}
\newcommand{\inset}[1]{\ifbool{togglechanges}
    {#1}  
    {\textcolor{green!50!black}{#1}}}

\newcommand{\insetODM}[1]{\ifbool{togglechanges}
    {#1}  
    {\textcolor{red!50!green}{#1}}}
\newcommand{\insetIK}[1]{\ifbool{togglechanges}
    {#1}  
    {\textcolor{blue!40!white}{#1}}}
\newcommand{\insetZTX}[1]{\ifbool{togglechanges}
    {#1}  
    {\textcolor{cyan!60!green}{#1}}}

\newcommand{\optional}[1]{\ifbool{togglechanges}
    {}    
    {\textcolor{yellow!50!orange!80!gray}{#1}}}

\newcommand{\citeremind}[1]{%
    [\textcolor{blue!75!black!80!yellow}{
        $\blacksquare$%
	    \ifthenelse{\isempty{#1}}
	        {}
	        {\textsuperscript{\tiny\textsf{#1}}}%
	}]\xspace}

\newcommand{\hkuaffil}{\footnotesize Department of Physics and HK Institute of Quantum Science and Technology, The University of Hong Kong, Pokfulam, Hong Kong, China}
\newcommand{\natlabaffil}{\footnotesize State Key Laboratory of Optical Quantum Materials, The University of Hong Kong, Pokfulam, Hong Kong, China}

\newcommand{\zjupaffil}{\footnotesize School of Physics, State Key Laboratory of Extreme Photonics and Instrumentation, and Zhejiang Province Key Laboratory of Quantum Technology and Device, Zhejiang University, Hangzhou, 310027, China}
\newcommand{\zjulaffil}{\footnotesize College of Optical Science and Engineering, Zhejiang University, Hangzhou, 310027, China}

\begin{document}
\title{Spatiotemporal free-electron vortices}

\author{Yeyang~Sun}
\affiliation{\hkuaffil}
\affiliation{\natlabaffil}
\author{Zetao~Xie}
\affiliation{\hkuaffil}
\affiliation{\natlabaffil}
\author{Zehai~Pang}
\affiliation{\hkuaffil}
\affiliation{\natlabaffil}
\author{Zhichao~Ruan}
\affiliation{\zjupaffil}
\affiliation{\zjulaffil}
\author{Yi~Yang}
\email{yiyg@hku.hk}
\affiliation{\hkuaffil}
\affiliation{\natlabaffil}

\begin{abstract}
Spatiotemporal optical vortices (STOVs), which host phase singularities in the coupled space--time plane and carry transverse orbital angular momentum, have opened new frontiers in structured-wave physics.
Extending this topological paradigm to free electrons promises atomic-scale angular momentum transfer and unconventional dispersive wave-packet dynamics, yet a practical realization in an ultrafast electron microscope remains elusive.
Here, we propose an all-optical scheme to generate and characterize spatiotemporal electron vortices (STEVs) via photon-induced near-field electron microscopy.
By coupling femtosecond electron pulses to a STOV at a tilted dielectric membrane, the optical spatiotemporal phase singularity is coherently transferred onto discrete electron energy sidebands.
Energy filtering then isolates tunable-order STEVs carrying the optical topological charge scaled by the sideband order.
We further introduce an interferometric readout at a second membrane that maps the ultrafast phase winding onto delay-dependent fork-shaped fringe dislocations, directly revealing both the magnitude and sign of the electron topological charge.
Finally, density-matrix simulations incorporating realistic electron energy spreads and free-space propagation confirm that the STEV persists as a robust coherence vortex with clearly resolved interferometric signatures.
\end{abstract}

\maketitle

Structured light provides a versatile tool for sculpting quantum matter waves~\cite{cronin2009optics,forbes2021structured,bliokh2023roadmap}. 
By tailoring the amplitude, phase, and polarization of optical fields, light can cool, trap, diffract, and coherently modulate the wave functions of atoms, molecules, and charged quantum particles like free electrons.
Such coherent control underpins high-precision matter-wave interferometry, quantum sensing, and fundamental tests of quantum mechanics~\cite{hornberger2012colloquium,arndt2014testing,degen2017quantum}.
A prominent example shared across atomic, molecular, and free-electron systems is the Kapitza--Dirac effect, in which standing light waves act as optical phase gratings that coherently split matter waves into discrete momentum states~\cite{kapitza1933reflection,gould1986diffraction,nairz2001diffraction,freimund2001observation,batelaan2007colloquium,lin2024ultrafast}.
Beyond momentum control, structured optical fields enable direct manipulation of the phases of matter waves. 
Time-modulated evanescent fields impart temporal phase shifts to cold atoms, producing quantized energy shifts~\cite{steane1995phase,szriftgiser1996atomic}. 
Interferometric polarizability measurements of neutral molecules similarly rely on optically induced phase shifts~\cite{gerlich2007kapitza,haslinger2013universal}.
Spatially tailored light fields imprint custom phase profiles onto Bose--Einstein condensates to generate quantized vortices~\cite{matthews1999vortices,andersen2006quantized}.
For free electrons, imprinting topological phase structures onto massive particles enables symmetry-selective scattering, modified transition selection rules, and sensitive probes of magnetic and chiral matter~\cite{verbeeck2010production,bliokh2017theory,lloyd2017electron,fang2024structured}.
So far, most matter-wave shaping schemes still manipulate spatial and temporal degrees of freedom independently, leaving the sculpted wave packets separable in space and time.

Nevertheless, new opportunities are emerging from unconventional spatiotemporal light architectures.
Optical wave-front engineering has recently progressed beyond purely spatial vortices carrying longitudinal orbital angular momentum (OAM)~\cite{coullet1989optical,allen1992orbital,wang2018recent,shen2019optical} into the coupled space--time domain.
A prominent example is the spatiotemporal optical vortex (STOV), a non-separable wave packet that hosts a phase singularity in the space--time plane and carries transverse OAM orthogonal to its propagation axis~\cite{jhajj2016spatiotemporal,hancock2019free,chong2020generation,bliokh2021spatiotemporal,huang2022spatiotemporal,huang2023topologically,wan2023optical}.
STOVs have already uncovered rich physics across dispersive propagation~\cite{hancock2021mode,chen2022time}, nonlinear frequency conversion~\cite{gui2021second,hancock2021second,fang2021controlling}, optical computing~\cite{huang2026experimental}, and wave--matter interactions~\cite{wang2021engineering}.
Extending spatiotemporal vortices from light to free electrons can bring transverse OAM to the atomic scale, opening a new regime of matter-wave dynamics and quantum sensing.

Coherent optical sculpting of free-electron wave packets has been spearheaded by ultrafast electron microscopy~\cite{zewail2010four,garcia2010optical,polman2019electron}.
Through photon-induced near-field electron microscopy (PINEM) or free-space ponderomotive coupling, optical fields can imprint tailored phase and momentum modulations onto electrons~\cite{barwick2009photon,feist2015quantum,garcia2021optical,de2025roadmap,ruimy2025free}, generating discrete energy sidebands and attosecond pulse trains along the longitudinal dimension~\cite{priebe2017attosecond,vanacore2018attosecond,morimoto2018diffraction}.
Coherent manipulation of the electron wave function underlies subcycle near-field imaging~\cite{ryabov2016electron,nabben2023attosecond}, Ramsey-type and homodyne interferometry~\cite{echternkamp2016ramsey,gaida2024attosecond,bucher2024coherently}, and quantum-state tomography~\cite{priebe2017attosecond,fang2026quantum}.
In the transverse spatial plane, wave-front engineering has progressed from static nanofabricated phase masks that generate conventional electron vortex beams~\cite{uchida2010generation,verbeeck2010production,mcmorran2011electron} to optical shaping via chiral near fields~\cite{vanacore2019ultrafast}, spatial light modulators~\cite{madan2022ultrafast,chirita2022transverse,ferrari2025realization}, and laser phase plates~\cite{schwartz2019laser}.
More recently, efforts have begun to structure electron pulses in space and time simultaneously.
In these schemes, electron coils with chiral charge and mass density but flat phase fronts~\cite{fang2024structured} and self-torqued electron wave packets carrying OAM~\cite{fang2026electron} have been realized, enabling phase winding about the electron propagation direction. 
However, a general approach for imprinting controllable spatiotemporal phase winding and transverse OAM onto free electrons has yet to be established.
\begin{figure*}[htbp]
    \centering
    \includegraphics[width=0.9\linewidth]{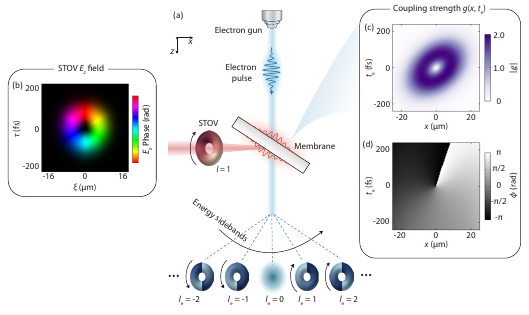}
\caption{
\textbf{Generation of STEVs via light--electron interaction.}
(a) Schematic of the proposed setup. Through a PINEM interaction with an incident STOV at a tilted membrane, a femtosecond electron pulse scatters into discrete energy sidebands carrying STEVs with spatiotemporal topological charges $l_{\mathrm{e}} = nl$.
(b) Spatiotemporal electric field $E_z(\xi, \tau)$ of the incident $l = 1$ STOV, with brightness and hue encoding amplitude and phase, respectively.
(c) Amplitude and (d) phase distributions of the spatiotemporal coupling strength $g(x, t_{\mathrm{e}})$, forming a doughnut-like profile with a helical phase in the $(x, t_{\mathrm{e}})$ plane. An incident peak electric field $E_{\mathrm{pk}}$ of approximately $2.8 \times 10^7~\mathrm{V/m}$ yields a maximum coupling strength of $\max{|g(x,t_e)|}\approx 2.2$.
}
    \label{fig:1}
\end{figure*}
Here, we propose an all-optical route to generate and measure spatiotemporal electron vortices (STEVs).
When a femtosecond electron pulse interacts with a STOV at a tilted dielectric membrane, near-field modulation imprints the optical spatiotemporal singularity onto discrete energy sidebands whose vortex charge equals the product of the sideband index and the incident optical charge.
Energy post-selection therefore accesses tunable-order STEVs through two complementary regimes---multiphoton excitation at strong modulation or single-photon transfer from higher-order STOVs at weak modulation.
A second membrane driven by a delayed, spatially uniform probe pulse interferes the STEV with an unmodulated reference pathway, converting the ultrafast phase winding into static fork-shaped dislocations that directly identify the order and handedness of the generated STEV.
As illustrated in Fig.~1(a), our generation scheme sends an ultrafast electron pulse emitted from the electron gun, propagating along the $z$ axis, to undergo a PINEM interaction with the optical field induced by an in-plane-polarized STOV propagating orthogonally along the $x$ axis onto a tilted membrane.
Here, we consider electron pulses with a kinetic energy of $E_0 = 183~\mathrm{keV}$ (corresponding to a velocity of $v_0 \approx 0.68\,c_0$, where $c_0$ is the speed of light in vacuum) and a duration of approximately $200~\mathrm{fs}$.
The incident STOV of topological charge $l$ has a central wavelength of $\lambda_0 = 1030~\mathrm{nm}$ (central angular frequency $\omega_0 = 2\pi c_0/\lambda_0$), a spatial width of $w_0 = 8~\mu\mathrm{m}$, and a temporal duration of $\tau_0 = 120~\mathrm{fs}$.
Because this in-plane-polarized pulse is paraxial ($w_0 \gg \lambda_0$), its incident electric field is predominantly $z$-polarized and takes the form $E_z(\xi,\tau) =
(E_{\mathrm{pk}}w_0\tau_0/4\pi)
(2\mathrm{e}/|l|)^{|l|/2}
\iint [w_0q/2+\mathrm{i}\,\mathrm{sgn}(l)\,
\tau_0(\omega-\omega_0)/2]^{|l|}
\exp[-w_0^2q^2/4-\tau_0^2(\omega-\omega_0)^2/4
+\mathrm{i}(q\xi-\omega\tau)]
\,\mathrm{d}\omega\,\mathrm{d}q$ [see Fig.~1(b)], where $E_{\mathrm{pk}}$ is the peak electric-field amplitude, $\xi$ is the spatial coordinate transverse to the optical propagation axis, $\tau$ is the optical co-moving time, and $q$ and $\omega$ are the corresponding transverse wave number and angular frequency (see Supplemental Material for the full-vector representation).
The interaction is mediated by a $50~\mathrm{nm}$-thick silicon nitride ($\mathrm{Si_3N_4}$) membrane with a refractive index of $2$, tilted in the $x$--$z$ plane such that its surface normal forms an angle of $\theta = 34^\circ$ with the incident electron beam to satisfy the phase-matching condition.
Upon scattering at the tilted membrane, the translational invariance of the optical field is broken: while transverse electric and magnetic deflections cancel out under phase matching~\cite{morimoto2018attosecond}, the longitudinal ($z$-polarized) component of the total optical field accelerates and decelerates the electrons to govern their coherent modulation.
We describe the electron wave packet in the reference frame co-moving with the electron pulse at velocity $v_0$ along the $z$ axis, using the shifted retarded time coordinate $t_{\mathrm{e}} = t - [z - z_{\mathrm{c}}(x)]/v_0$, where $t$ is the laboratory time, $z$ is the longitudinal coordinate, and $z_{\mathrm{c}}(x)$ denotes the longitudinal position of the membrane midplane at transverse coordinate $x$.
Defined in this way, $t_{\mathrm{e}}$ remains invariant along a free-electron trajectory and directly equals the arrival time of the electron at the membrane midplane.
Prior to the interaction, we model the incident electron wave packet as a Gaussian envelope $\psi_{\mathrm{i}}(x, t_{\mathrm{e}}) = \psi_0 \exp\!\left(-\frac{x^2}{\sigma_x^2} - \frac{t_{\mathrm{e}}^2}{\sigma_t^2}\right)$, where $\psi_0$ is a normalization constant, while $\sigma_x$ and $\sigma_t$ denote the $1/\mathrm{e}$ amplitude half-widths in space and time, respectively.
After interacting with the optical field, the electron wave function evolves as $\psi_\mathrm{f}(x, t_{\mathrm{e}}) = U_1 \psi_\mathrm{i}(x, t_{\mathrm{e}})$, where $U_1 = \exp\bigl\{\mathrm{i}\,\operatorname{Im}\bigl[g(x, t_{\mathrm{e}})\bigr]\bigr\}$ is the unitary time-evolution operator of the generation stage, and the spatiotemporal electron--light coupling strength $g(x, t_{\mathrm{e}})$ is given by
\begin{equation}
    g(x, t_{\mathrm{e}}) = \frac{q_{\mathrm{e}} v_0}{\hbar} \iint \frac{1}{\omega} \tilde{E}_z(x, t_{\mathrm{e}}, \omega)\mathrm{e}^{-\mathrm{i}\omega t}\,\mathrm{d}\omega\,\mathrm{d}t,
\end{equation}
where $q_\mathrm{e}$ ($q_\mathrm{e} < 0$) is the electron charge, $v_0$ is the velocity of the incident electron, $\hbar$ is the reduced Planck constant, and $\tilde{E}_z(x, t_{\mathrm{e}}, \omega)$ denotes the Fourier-transformed spectral complex amplitude of the longitudinal ($z$-component) total electric field evaluated along the electron trajectory.
This total field $\tilde{E}_z(x, t_{\mathrm{e}}, \omega)$ consists of the incident, reflected, and transmitted waves and is calculated via the spatiotemporal angular spectrum method (see Supplemental Material).
Using the Jacobi--Anger identity, the scattered state can be expanded into discrete energy sidebands as
\begin{equation}\label{eq:series}
    \psi_\mathrm{f} (x, t_\mathrm{e})= \psi_\mathrm{i}(x, t_\mathrm{e})\sum_n J_n\!\left[|g(x, t_\mathrm{e})|\right]\exp(\mathrm{i} n \phi),
\end{equation}
where $\phi(x, t_\mathrm{e}) = \arg\!\left[g(x, t_\mathrm{e})\right]$ is the phase of the coupling strength. 
The resulting $g(x, t_{\mathrm{e}})$ inherits the spatiotemporal singularity of the incident $l = 1$ STOV, exhibiting a central amplitude null [Fig.~1(c)] encircled by a continuous $2\pi$ phase winding in $\phi(x, t_{\mathrm{e}})$ [Fig.~1(d)].
Through \Cref{eq:series}, each nonzero energy sideband ($n \neq 0$) acquires the spatiotemporal phase $n\phi(x, t_{\mathrm{e}})$, thereby transferring the vortex onto the scattered electron wave packet [\Cref{fig:1}(a)].
\begin{figure}[htbp]
    \centering
    \includegraphics[width=1\linewidth]{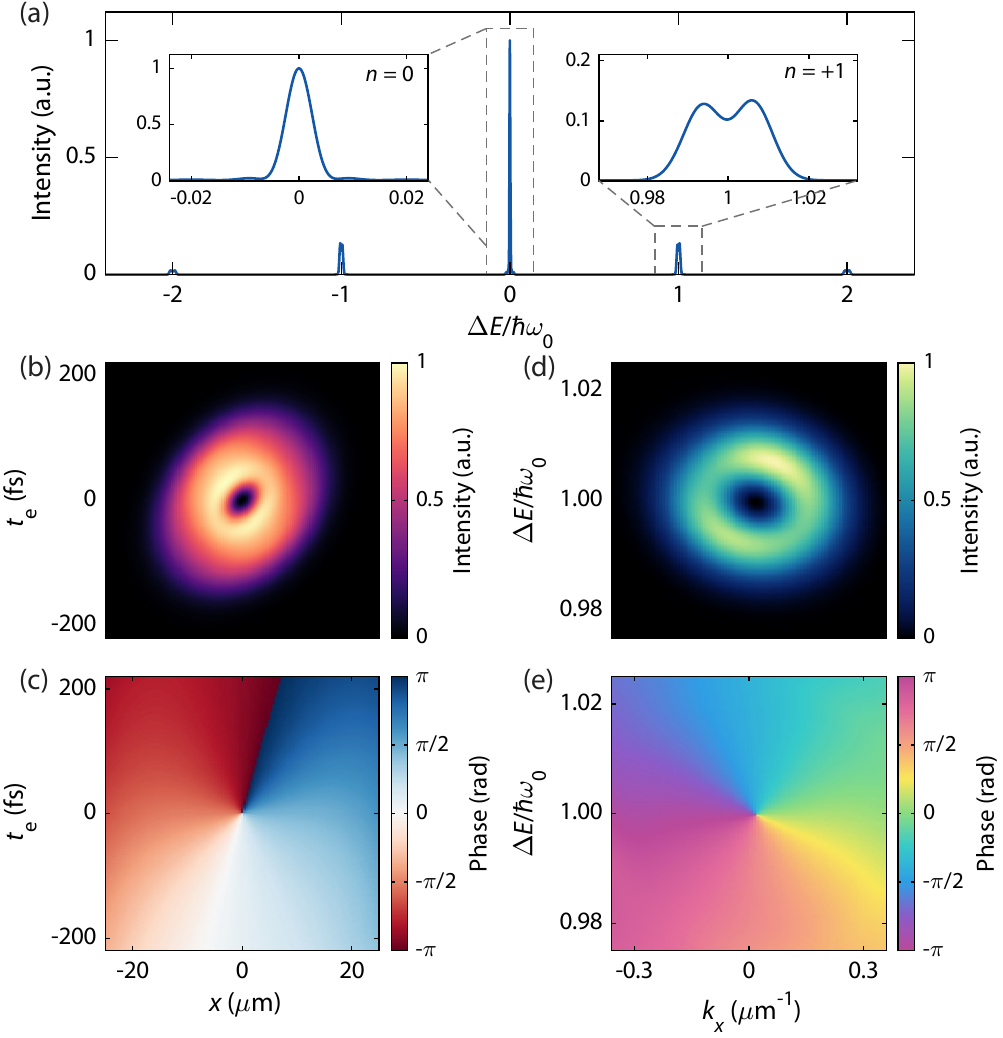}
    \caption{
    \textbf{Electron energy spectrum and the $n = +1$ STEV sideband.}
    (a) Scattered electron energy spectrum. Insets show zoomed-in views of the $n = 0$ and $n = +1$ peaks. The $n = 0$ peak remains Gaussian, whereas the $n = +1$ sideband exhibits a shallow central dip.
    (b) Spatiotemporal intensity and (c) phase distributions of the energy-filtered $n = +1$ sideband.
    (d) Corresponding intensity and (e) phase distributions in the momentum--energy domain.}
    \label{fig:2}
\end{figure}

Under weak modulation strength,
the resulting electron energy spectrum [\Cref{fig:2}(a)] is dominated by single-photon absorption and emission ($n = \pm 1$), with weaker higher-order contributions.
Energy-filtering the $n = +1$ sideband reveals a $+1$-order STEV in the $(x, t_{\mathrm{e}})$ plane, with an annular probability density vanishing at $(x = 0, t_{\mathrm{e}} = 0)$ [\Cref{fig:2}(b)] and a full $2\pi$ phase circulation around the origin [\Cref{fig:2}(c)].
Because a spatiotemporal vortex preserves its topology under the two-dimensional space--time Fourier transform, this singularity reappears in the conjugate momentum--energy domain $(k_x, \Delta E/\hbar\omega_0)$, where $\Delta E = E - E_0$ denotes the electron energy shift.
Specifically, the $n = +1$ sideband exhibits a hollow spectral distribution vanishing at $(k_x = 0, \Delta E/\hbar\omega_0 = 1)$ [\Cref{fig:2}(d)] together with a corresponding $2\pi$ phase singularity [\Cref{fig:2}(e)], directly evidencing the non-separable correlation between transverse momentum and electron energy.
Integrating this momentum--energy distribution over $k_x$ also explains the contrasting line shapes in the insets of~\Cref{fig:2}(a): whereas the unmodulated $n = 0$ peak retains a single Gaussian profile, the vortex void in~\Cref{fig:2}(d) imprints a shallow dip at $\Delta E/\hbar\omega_0 = 1$ onto the $n = +1$ sideband.
\begin{figure*}[htbp]
    \centering
    \includegraphics[width=0.7\linewidth]{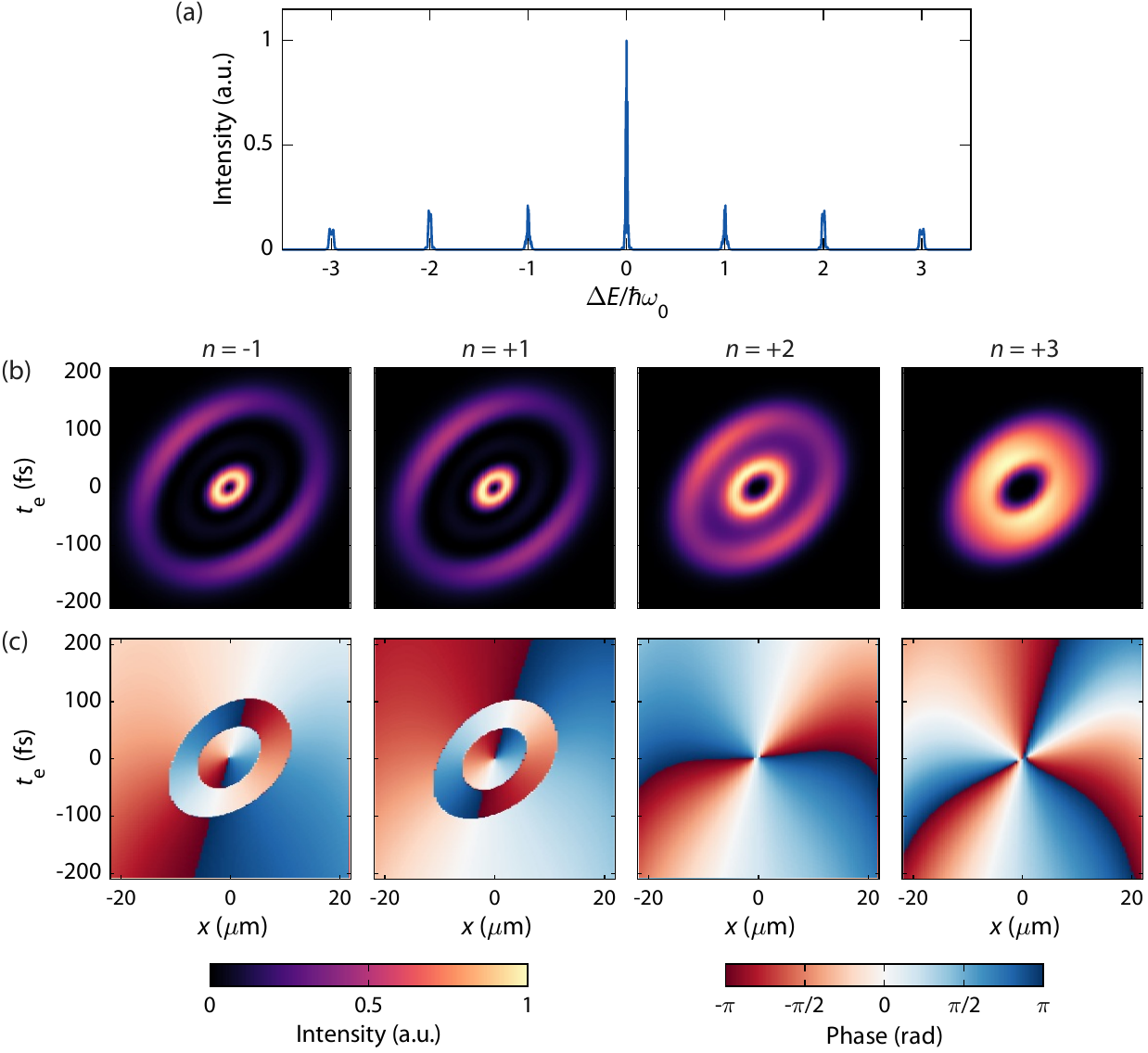}
    \caption{
    \textbf{Higher-order STEV generation via multiple energy sidebands.}
(a) Scattered electron energy spectrum versus $\Delta E/\hbar\omega_0$ for an incident $l = 1$ STOV under strong modulation with $\max{|g(x,t_e)|}\approx 4.2$, exhibiting discernable discrete sidebands up to $|n| = 3$.
(b) Spatiotemporal probability densities and (c) corresponding phase distributions of the energy-filtered sidebands $n = -1, +1, +2$, and $+3$ (left to right) in the $(x, t_{\mathrm{e}})$ plane. Each sideband hosts a dark vortex core with an $|n|$-fold phase winding that increases counterclockwise for energy gain ($n > 0$) and clockwise for energy loss ($n < 0$), consistent with $l_{\mathrm{e}} = nl$. For $n = \pm 1$, when $\max|g(x,t_e)|$ exceeds the first positive zero of $J_1$, the wave packet develops a concentric double-ring profile and an annular $\pi$ phase jump without altering the central topological charge.}

    \label{fig:3}
\end{figure*}

Beyond the fundamental $n = +1$ sideband, each scattered order $n$ acquires a topological charge $l_{\mathrm{e}} = nl$ directly from the phase factor $n\phi(x, t_{\mathrm{e}})$ in~\Cref{eq:series}.
To access these higher-order states with the same $l = 1$ STOV, we increase the incident optical field until the peak coupling reaches $\max{|g(x,t_e)|}\approx 4.2$, populating multiple discernible sidebands up to $|n| = 3$ in the electron energy spectrum [\Cref{fig:3}(a)].
Their corresponding spatiotemporal probability densities and phase distributions for $n = -1, +1, +2$, and $+3$ are shown in~\Cref{fig:3}(b, c).
Each nonzero sideband hosts a dark vortex core around which the phase winds $|n|$ times, increasing counterclockwise for energy gain ($n > 0$) and clockwise for energy loss ($n < 0$), in direct agreement with $l_{\mathrm{e}} = nl$.
For $n = \pm 1$ [\Cref{fig:3} (b, c) left], because $\max{|g(x,t_e)|}\approx 4.2$ exceeds the first positive zero of $J_1$ ($\approx 3.83$), the wave packet develops a concentric double-ring intensity profile and an annular $\pi$ phase jump without altering the central topological charge.
By contrast, a single-ring profile persists whenever $\max{|g(x,t_e)|}$ stays below the first positive zero of $J_{n}$, as in~\Cref{fig:2}(b, c) and for $n = +2, +3$ in \Cref{fig:3} (b, c) right panel.

Because the electron topological charge is directly tied to the discrete sideband order, isolating a specific sideband with an energy filter selectively prepares a STEV of tunable order and handedness.
Alternatively, higher-order STEVs can also be imprinted onto the $n = \pm 1$ sidebands at moderate coupling strengths by using an incident STOV with $l > 1$ (see Supplemental Material), providing a second route to tune $l_{\mathrm{e}}$ alongside the sideband order $n$.
\begin{figure*}[htbp]
    \centering
    \includegraphics[width=\linewidth]{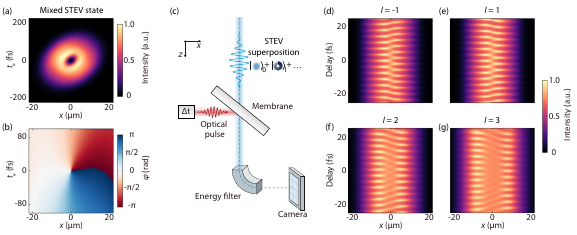}
    \caption{
    \textbf{Partially coherent STEVs and interferometric characterization.}
(a) Spatiotemporal probability density $\rho_{+1}(x, t_{\mathrm{e}}; x, t_{\mathrm{e}})$ of a partially coherent STEV ($l = 1$), and (b) its phase distribution $\arg[\rho_{\mathrm{ref}}(x, t_{\mathrm{e}})]$ relative to a reference point $(x_{\mathrm{ref}}, t_{\mathrm{ref}})$, demonstrating STEV generation under partial temporal coherence.
(c) Schematic of the interferometric readout. After free-space propagation, the modulated electron pulse interacts with a delayed optical probe pulse at a second tilted membrane, and an energy filter directs the $n = +1$ sideband onto a electron detector.
(d--g) Simulated time-integrated interferograms in the $(x, \Delta t)$ plane for incident STOVs with topological charges (d) $l = -1$, (e) $l = 1$, (f) $l = 2$, and (g) $l = 3$. Nearly horizontal interference fringes exhibit a central fork-shaped dislocation whose orientation and number of extra fringes directly reveal the sign and order of $l_{\mathrm{e}}$.}
    \label{fig:4}
\end{figure*}

The calculations above assume a fully coherent (pure-state) electron pulse.
In realistic ultrafast electron microscopes, however, the coherence time is typically much shorter than the pulse duration.
For a standard field-emission source with an energy spread of $\delta E \approx 0.3\text{--}0.7\,\mathrm{eV}$, this corresponds to $\tau_{\mathrm{c}} \approx 2\text{--}5\,\mathrm{fs}$.
Such a partially coherent (mixed-state) incident electron pulse is described by the density matrix~\cite{lavstovivckova2026quantum}
\begin{equation}
    \rho_{\mathrm{i}}(x, t_{\mathrm{e}}; x', t_{\mathrm{e}}') = \sum_{t_0} w_{t_0} \psi_{\mathrm{i}}(x, t_{\mathrm{e}} - t_0)\psi_{\mathrm{i}}^*(x', t_{\mathrm{e}}' - t_0),
\end{equation}
where $\psi_{\mathrm{i}}(x, t_{\mathrm{e}} - t_0)$ denotes a coherent constituent wave packet emitted at time $t_0$ with duration $\tau_{\mathrm{c}}$, and $w_{t_0}$ is the emission probability weight spanning a $200\,\mathrm{fs}$ pulse envelope.
Denoting the PINEM scattering operator in~\Cref{eq:series} as $U_1$ (such that $\psi_{\mathrm{f}} = U_1\psi_{\mathrm{i}}$), the density operator after the interaction evolves as
\begin{equation}
    \rho_{\mathrm{f}} = U_1 \rho_{\mathrm{i}} U^\dagger_1.
\end{equation}
Isolating the $n = +1$ sideband from $\rho_{\mathrm{f}}$ yields the filtered density matrix $\rho_{+1}$, whose diagonal elements $\rho_{+1}(x, t_{\mathrm{e}}; x, t_{\mathrm{e}})$ give the spatiotemporal probability density shown in~\Cref{fig:4}(a) for $l = 1$ and $\tau_{\mathrm{c}} = 5\,\mathrm{fs}$.
Despite the short coherence time, the wave packet preserves a well-defined ring-like profile with a central intensity null, because $|g(x, t_{\mathrm{e}})|$ vanishes at the STOV singularity for every constituent wave packet.
Since a mixed state lacks a single global wave-function phase, we probe its phase structure through the off-diagonal elements $\rho_{\mathrm{ref}}(x, t_{\mathrm{e}}) \equiv \rho_{+1}(x, t_{\mathrm{e}}; x_{\mathrm{ref}}, t_{\mathrm{ref}})$ for a fixed reference point $(x_{\mathrm{ref}}, t_{\mathrm{ref}})$.
As shown in~\Cref{fig:4}(b), $\arg(\rho_{\mathrm{ref}})$ exhibits a clear $2\pi$ phase winding around $(x = 0, t_{\mathrm{e}} = 0)$, confirming that the spatiotemporal phase singularity persists as a coherence vortex.
To experimentally characterize the spatiotemporal topological charge of the generated STEVs, we propose an interferometric detection scheme [\Cref{fig:4}(c)].
After free-space propagation over an inter-membrane distance $L = 18\,\mathrm{cm}$, a typical separation between pre-modulation and interaction stages in ultrafast electron microscopes, the modulated electron pulse interacts at a second identical tilted membrane with a spatially uniform, $20\,\mathrm{fs}$ probe laser pulse delayed by $\Delta t$.
Applying this evolution to the mixed state $\rho_{\mathrm{f}}$ yields the output density operator
\begin{equation}
    \rho_{\mathrm{out}}(\Delta t) = U_2(\Delta t) U_{\mathrm{free}} \rho_{\mathrm{f}} U_{\mathrm{free}}^\dagger U_2^\dagger(\Delta t).
\end{equation}
Here, $U_{\mathrm{free}} = \exp\bigl[(\mathrm{i}\hbar L / 2m_{\mathrm{e}}\gamma^3 v_0^3)\,\partial^2/\partial t_{\mathrm{e}}^2\bigr]$ describes dispersive free-space propagation, and $U_2(\Delta t)$ is the unitary PINEM scattering operator of the probe stage with coupling strength $g_2(x, t_{\mathrm{e}} - \Delta t)$ and phase $\phi_2 = \arg(g_2)$.
Because this evolution acts linearly on $\rho_{\mathrm{i}}$, interference occurs internally within each coherent constituent wave packet.
In the weak-coupling regime, where the first interaction predominantly populates the $n = 0$ and $n = \pm 1$ states and the probe induces mainly single-photon transitions, the resulting $n = +1$ component of each constituent wave packet is given by
\begin{equation}
    \psi_{+1}^{(2)} \simeq J_0(|g_2|)\psi_{+1,L} + J_1(|g_2|)\mathrm{e}^{\mathrm{i}\phi_2}\psi_{0,L},
\end{equation}
where $\psi_{0,L}$ and $\psi_{+1,L}$ denote the $n = 0$ and $n = +1$ sidebands after propagating distance $L$.
Physically, the probe pulse coherently scatters a fraction of the unmodulated $n = 0$ electrons into the $n = +1$ sideband ($E_0 + \hbar\omega_0$), where they interfere with the pre-existing $n = +1$ STEV.
An energy filter then selects this $n = +1$ channel and projects it onto an electron detector.
Although the detector integrates the intensity over time and cannot directly resolve the ultrafast wave packet, scanning $\Delta t$ sequentially samples the STEV and maps its spatiotemporal phase onto delay-dependent spatial interference fringes in the $(x, \Delta t)$ plane.
Figure~4(d--g) presents the resulting time-integrated interferograms for the partially coherent electron pulse ($\tau_c = 5~\mathrm{fs}$) driven by incident STOVs with $l = -1, 1, 2$, and $3$, respectively.
Because the dispersive walk-off between the $n = 0$ and $n = +1$ pathways ($\approx 1.8~\mathrm{fs}$) remains shorter than $\tau_c$, clear interference fringes survive despite the short coherence time.
As the relative phase between the two pathways oscillates with $\Delta t$, nearly horizontal fringes form across the $(x, \Delta t)$ plane, featuring a prominent fork-shaped dislocation at $(x = 0, \Delta t = 0)$.
For $l = -1$ [Fig.~4(d)], a single bright fringe bifurcates rightward along $+x$, yielding one additional fringe in the right half-plane ($x > 0$) relative to the left half-plane ($x < 0$).
Reversing the incident charge to $l = 1$ [Fig.~4(e)] inverts the fork orientation so that it opens leftward along $-x$, unambiguously revealing the vortex chirality.
For higher-order vortices with $l = 2$ [Fig.~4(f)] and $l = 3$ [Fig.~4(g)], the dislocation splits into two and three extra fringes, respectively, while the central low-visibility region widens in accordance with the larger dark core of higher-order STEVs.
Thus, the multiplicity and orientation of the fork dislocation provide a direct readout of both the magnitude and sign of $l_{\mathrm{e}}$.
Together, these results confirm that both the generation and interferometric characterization of STEVs remain robust against finite temporal coherence and free-space dispersion under realistic ultrafast electron microscope conditions.

In summary, we have proposed an all-optical scheme based on PINEM at a tilted dielectric membrane to generate and characterize STEVs in an ultrafast electron microscope.
Coherent near-field coupling with a STOV imprints the optical phase singularity onto discrete electron sidebands, forming non-separable wave packets with coupled vortices in spacetime and the momentum--energy domain.
In the energy spectrum, this dual-domain vortex structure directly manifests as a central dip in each nonzero sideband peak.
Entering the strong-coupling regime further populates higher-order sidebands obeying the linear charge scaling $l_{\mathrm{e}} = nl$.
Energy post-selection thus provides a dynamic, all-optical route to higher-order STEVs with controllable topological charges.
In addition, we have devised an interferometric measurement method using a delayed optical probe at a second membrane followed by energy-filtered, time-integrated imaging.
Even under realistic electron energy spreads and free-space dispersion, the resulting interferograms exhibit a distinct fork-shaped fringe dislocation, confirming that the STEV survives as a coherence vortex.
The orientation and number of extra fringes directly reveal both the handedness and order of the STEV.
Looking ahead, this platform enables programmable non-separable matter-wave engineering, delivering transverse orbital angular momentum on femtosecond timescales and atomic length scales.
Such structured electrons could open avenues for ultrafast probing of chiral and magnetic excitations, as well as transferring transverse angular momentum to extreme-ultraviolet and x-ray radiation.



\bibliographystyle{apsrev4-2}
\bibliography{references}

\end{document}